\documentclass[reprint, superscriptaddress, amsmath, amssymb, aps, pre, floatfix, longbibliography]{revtex4-2}
\usepackage{graphicx}
\usepackage{float}
\usepackage{amsmath}

\usepackage[dvipsnames]{xcolor}
\usepackage[colorlinks=true,hyperfootnotes=true,breaklinks=true,allcolors=RoyalBlue]{hyperref}

\begin{document}

\title{Structural balance, directed attitudes and social fields in systems of two groups}

\author{Maciej Wo{\l}oszyn}
\thanks{ORCID~\href{https://orcid.org/0000-0001-9896-1018}{0000-0001-9896-1018}}
\email{woloszyn@agh.edu.pl}
\affiliation{\href{https://ror.org/00bas1c41}{AGH University}, Faculty of Physics and Applied Computer Science, al.~Mickiewicza~30, 30-059 Krak\'ow, Poland}

\author{Malgorzata J. Krawczyk}
\thanks{ORCID~\href{https://orcid.org/0000-0003-4030-6955}{0000-0003-4030-6955}}
\email{malgorzata.krawczyk@agh.edu.pl}
\affiliation{\href{https://ror.org/00bas1c41}{AGH University}, Faculty of Physics and Applied Computer Science, al.~Mickiewicza~30, 30-059 Krak\'ow, Poland}

\author{Maria Nawojczyk}
\thanks{ORCID~\href{https://orcid.org/0000-0003-4754-2061}{0000-0003-4754-2061}}
\email{marnaw@agh.edu.pl}
\affiliation{\href{https://ror.org/00bas1c41}{AGH University}, Faculty of Humanities, al.~Mickiewicza~30, 30-059 Krak\'ow, Poland}

\author{Krzysztof Ku{\l}akowski}
\thanks{ORCID~\href{https://orcid.org/0000-0003-1168-7883}{0000-0003-1168-7883}}
\email{kulakowski@fis.agh.edu.pl}
\affiliation{\href{https://ror.org/00bas1c41}{AGH University}, Faculty of Physics and Applied Computer Science, al.~Mickiewicza~30, 30-059 Krak\'ow, Poland}

\date{\today}

\begin{abstract}
 This work considers a system described by a complete weighted graph, where directed link weights represent social attitudes.
 The system comprises two groups of sizes $N_1$ and $N_2$, with nodes in each group sharing identical link structures.
 The dynamics is governed by time-evolution equations incorporating terms that drive the system toward structurally balanced or jammed states.
 These equations of motion are extended by four external fields to qualitatively reproduce empirical data on social groups and their relations.
 To this end, the equations of motion are solved numerically for a large set of uniformly distributed initial conditions to determine the frequency of observed fixed points.
 To allow for comparison with available data, effective values of the directed links are calculated by accounting for the sizes of the basins of attraction of particular stable fixed points.
\end{abstract}

\maketitle

\section{Introduction}

Within the mathematical social sciences, weighted and directed networks represent a crucial extension of traditional network paradigms~\cite{wafa,squar,wdn}. In this framework, link weights quantify the intensity of social interactions, while directed edges capture inherent asymmetries -- recognizing that an attitude $x_{AB}$ directed from agent A toward B may differ fundamentally from the reciprocal attitude $x_{BA}$. By modeling the dynamics of these interpersonal relations, this work aligns with and contributes to the "relational turn" in contemporary sociology~\cite{dep,selg}.

The evolution of these attitudes has been the subject of numerous attempts to describe the phenomenon known as "Heider balance" or "structural balance" \cite{red,noa,jah,kk}. This dynamics is supposed to remove cognitive dissonance, suffered when the partition into enemies and friends is not coherent \cite{fest,joel}. In a balanced state, the network is composed of two groups, internally friendly but mutually hostile.
In particular, the balance condition applied to a triad $(ijk)$ yields $x_{ij}x_{ik}x_{kj}>0$~\cite{pham}.
For signed graphs, where $x_{ij}=\pm 1$, the condition is $x_{ij}x_{ik}x_{kj}=+1$ \cite{jm19,grecy}. In complete graphs, the condition "all triads balanced" is equivalent to "the whole graph balanced" \cite{hara}. We note that for each triad $(ijk)$ the balance condition makes the links symmetric: $x_{ij}=x_{ik}x_{kj}=x_{ij}x_{jk}x_{ki}x_{ij}=x_{jk}x_{ki}=x_{ji}$. In effect, there is no need to consider asymmetric links in balanced configurations of complete signed graphs.

For a given complete graph, its stationary state, whether it is balanced or not, depends on the initial state and the actual rule of evolution. For signed networks, probabilistic algorithms are well established \cite{red,kar,hkm}. Deterministic rules have been applied both for signed graphs \cite{zb2,mjk} and for weighted graphs, where links are represented by real numbers (for a short review, see \cite{kk}). Here we are interested not only in balanced states, but also in the so-called jammed states \cite{red}, i.e., imbalanced stationary states, which appear as the result of a given deterministic algorithm.

The algorithm applied here is made up of two elements. The first is the set of four differential equations of motion for links $x_{ij}$, taken from our earlier approach \cite{jm19}. According to this model, the network is divided into two groups and the network structure is the same for all nodes within a given group. That is, all links within the first group are represented by one variable $x_{11}$, and all links within the second group are represented by another variable $x_{22}$. By definition, these variables are symmetric, hence the notation. We also have the variable $x_{12}$ which represents the relation of nodes in group 1 to nodes in group 2, and the variable $x_{21}$ in the analogous role.

The second element of our algorithm is an external field \cite{def}, coupled with the link variables. Its role is to enhance or to reduce the frequency of a given orientation of the signs, depending on the field value and orientation, up or down. This field is applied selectively, i.e., it can be coupled with a given element $x_{ij}$ only; hence the notation $h_{ij}$, used below. The term with $h_{ij}$ alludes to the theory of the social field (SF) by Kurt Lewin \cite{KL1}. Perhaps the most accepted part of Lewin's scientific achievement is the statement that the behavior $b$ of a person $p$ depends on this person and the environment $E$: $b=f(p,E)$ \cite{KL1}; this environment can be identified as SF. In other words, SF includes all factors that determine the behavior of an individual, except the state of this individual herself \cite{KL1}. To give an example, Lewin writes: 'In Mark Twain's \textit{Life on the Mississippi}, the passengers on the boat enjoy the "scenery", but for the pilot the V shape of the two hills, which a passenger admires, means a signal to turn sharply...' \cite{KL}, p. 74. It is the difference between passengers and pilot that makes it necessary to include the person $p$ in the equation, because the environment is the same for both. 

We note that an external field has been integrated into the Heider balance theory in \cite{olo,zb3,zb4}. In these works, the field is homogeneously coupled to all links, and their asymmetry is not considered. In this sense, we consider our approach here to be original.

The next section is devoted to the mathematical form of our model. In the third section, the procedure for the theoretical calculation of the mean attitude values is described. Next, we refer to real data on intra- and inter-group attitudes. Namely, we identify the ranges of fields in which the statistics of fixed points qualitatively reproduce selected data taken from the literature. The last section is devoted to discussion.

\section{Model equations}

Four equations \eqref{eq:x} of the time evolution of the link variables $x_{11}$,  $x_{22}$, $x_{12}$, and $x_{21}$ describe the dynamics of relations within and between the groups:
\begin{equation}
\begin{aligned}
\dot{x}_{11}&\!=\!(1\!-\!x_{11}^2)\!\left[(N_1\!-\!2)x_{11}^2\!+\!N_2x_{12}x_{21}\!+\!h_{11}\right]\\
\dot{x}_{22}&\!=\!(1\!-\!x_{22}^2)\!\left[(N_2\!-\!2)x_{22}^2\!+\!N_1x_{12}x_{21}\!+\!h_{22}\right]\\
\dot{x}_{12}&\!=\!(1\!-\!x_{12}^2)\!\left[(N_1\!-\!1)x_{11}x_{12}\!+\!(N_2\!-\!1)x_{12}x_{22}\!+\!h_{12}\right]\\
\dot{x}_{21}&\!=\!(1\!-\!x_{21}^2)\!\left[(N_2\!-\!1)x_{22}x_{21}\!+\!(N_1\!-\!1)x_{21}x_{11}\!+\!h_{21}\right]
\end{aligned}
\label{eq:x}
\end{equation} 
They are designed to keep the values of these variables within the range $[-1,+1]$, hence the prefactor $(1-x_{ij}^2)$ in each equation.
The next factor in square brackets is constructed to reflect the tendency to eliminate cognitive dissonance. In the simplest original version \cite{kk} it reads $\sum_{k} x_{ik}x_{kj}$. As in \cite{jm19}, we assume that the network structure consists of two groups of nodes, with $N_1$ and $N_2$ individuals, respectively, and with identical structure within the groups. Hence, the contribution to the sum of identical elements can be written as one element multiplied by $N_1$ or $N_2$. Finally, the terms $h_{ij}$ act as to shift $x_{ij}$ towards positive or negative values, depending on the sign and value of the field.

The network topology is supposed to be a complete graph. This makes sense if the group size is a dozen. The numbers obtained are meant as averages over many such communities. Then the dependence of the stability conditions on $N_1$ and $N_2$ is supposed to be fulfilled for at least a fraction of the communities.

As formulated above and shown in detail in Table~\ref{tab:stab_cond}, the stability conditions of particular fixed points depend on the size of the groups $N_1$ and $N_2$. 
It would be easy to reformulate these conditions with intensive functions $g_{ij}$ defined, for example, as $h_{ij}=(N-2)g_{ij}$, where $N=N_1+N_2$. 
For a large $N$, an approximation could be used: $N_1\approx Nx$, $N_2\approx Ny$, where $x+y=1$. To be exact, we maintain the formulation as in Eq.~\eqref{eq:x}.

\begin{table*}
    \centering
    \begin{tabular}{c@{\hskip 4em}l@{\hskip 2em}l@{\hskip 2em}l@{\hskip 2em}l}
         \hline \hline
         $(x^{*}_{11},x^{*}_{22},x^{*}_{12},x^{*}_{21})$ & \multicolumn{3}{c}{Stability condition} \\
         \hline \hline
         $(+1,+1,+1,+1)$ & $h_{11}>-(N-2)$ & $h_{22}>-(N-2)$ & $h_{12}>-(N-2)$ & $h_{21}>-(N-2)$  \\
         $(+1,+1,-1,-1)$ & $h_{11}>-(N-2)$ & $h_{22}>-(N-2)$ & $h_{12}<N-2$ & $h_{21}<N-2$  \\         
         $(+1,-1,+1,+1)$ & $h_{11}>-(N-2)$ & $h_{22}<-(N-2)$ & $h_{12}>-\Delta N$ & $h_{21}>-\Delta N$  \\
         $(+1,-1,-1,-1)$ & $h_{11}>-(N-2)$ & $h_{22}<-(N-2)$ & $h_{12}<\Delta N$ & $h_{21}<\Delta N$  \\
         \hline
         $(+1,+1,+1,-1)$ & $h_{11}>-(\Delta N-2)$ & $h_{22}>\Delta N+2$ & $h_{12}>-(N-2)$ & $h_{21}<N-2$  \\         
         $(+1,+1,-1,+1)$ & $h_{11}>-(\Delta N-2)$ & $h_{22}>\Delta N+2$ & $h_{12}<N-2$ & $h_{21}>-(N-2)$  \\         
         $(+1,-1,+1,-1)$ & $h_{11}>-(\Delta N-2)$ & $h_{22}<\Delta N+2$ & $h_{12}>-\Delta N$ & $h_{21}<\Delta N$  \\
         $(+1,-1,-1,+1)$ & $h_{11}>-(\Delta N-2)$ & $h_{22}<\Delta N+2$ & $h_{12}<\Delta N$ & $h_{21}>-\Delta N$  \\
         \hline
         $(-1,+1,+1,+1)$ & $h_{11}<-(N-2)$ & $h_{22}>-(N-2)$ & $h_{12}>\Delta N$ & $h_{21}>\Delta N$  \\
         $(-1,+1,-1,-1)$ & $h_{11}<-(N-2)$ & $h_{22}>-(N-2)$ & $h_{12}<-\Delta N$ & $h_{21}<-\Delta N$  \\
         $(-1,-1,+1,+1)$ & $h_{11}<-(N-2)$ & $h_{22}<-(N-2)$ & $h_{12}>N-2$ & $h_{21}>N-2$  \\
         $(-1,-1,-1,-1)$ & $h_{11}<-(N-2)$ & $h_{22}<-(N-2)$ & $h_{12}<-(N-2)$ & $h_{21}<-(N-2)$  \\
         \hline
         $(-1,+1,+1,-1)$ & $h_{11}<-(\Delta N-2)$ & $h_{22}>\Delta N+2$ & $h_{12}>\Delta N$ & $h_{21}<-\Delta N$  \\
         $(-1,+1,-1,+1)$ & $h_{11}<-(\Delta N-2)$ & $h_{22}>\Delta N+2$ & $h_{12}<-\Delta N$ & $h_{21}>\Delta N$  \\
         $(-1,-1,+1,-1)$ & $h_{11}<-(\Delta N-2)$ & $h_{22}<\Delta N+2$ & $h_{12}>N-2$ & $h_{21}<-(N-2)$  \\
         $(-1,-1,-1,+1)$ & $h_{11}<-(\Delta N-2)$ & $h_{22}<\Delta N+2$ & $h_{12}<-(N-2)$ & $h_{21}>N-2$  \\
         \hline
    \end{tabular}
    \caption{Stability conditions for the fixed points with $x^{*}_{ij}=\pm 1$ in terms of the total number of nodes, $N=N_1+N_2$, and the difference between the sizes of both groups, $\Delta N = N_1 - N_2$.}
    \label{tab:stab_cond}
\end{table*}

Having the fixed points of these equations, we determine the sizes of their basins of attraction, i.e., the probabilities $w(Y)$ that the evolution drives the system to a given fixed point $Y$, when started from random initial conditions. Obviously, these sizes depend on the fields $h_{ij}$. To compare the results with data from the literature, we calculate the mean values of $x_{ij}$ as
\begin{equation}
  \bar x_{ij} =  \sum_Y w(Y,\textbf{h}) x^*_{ij}(Y) ,
\end{equation}
where $w(Y,\bf{h})$ is the size of the attraction basin of $Y$ (that is, the fraction of initial states that end up in the fixed point $Y$), and $\bf{h}$ stands for the set of field parameters 
$\{h_{11},h_{22},h_{12},h_{21}\}$. 
The set of fixed points considered is limited to the cases where $x^*_{ij}=\pm1$. 
This condition is fulfilled for $2^4$ fixed points. In this way, we exclude the solutions where some relation within the group or between the groups is weaker or vanishes. In particular, although relatively frequent, the fixed point $(0,0,0,0)$ is excluded.

Eq.~\eqref{eq:x} was solved numerically for $N_1=6$ and $N_2=3$ with adaptive step-size and strict stability control. In the case of initial conditions that led to numerically unstable behavior, numerical calculations were repeated on high-precision numerical types (40-digit precision).

\section{Fixed points and their basins of attraction}

\begin{figure}
    \centering
    \includegraphics[width=0.99\linewidth]{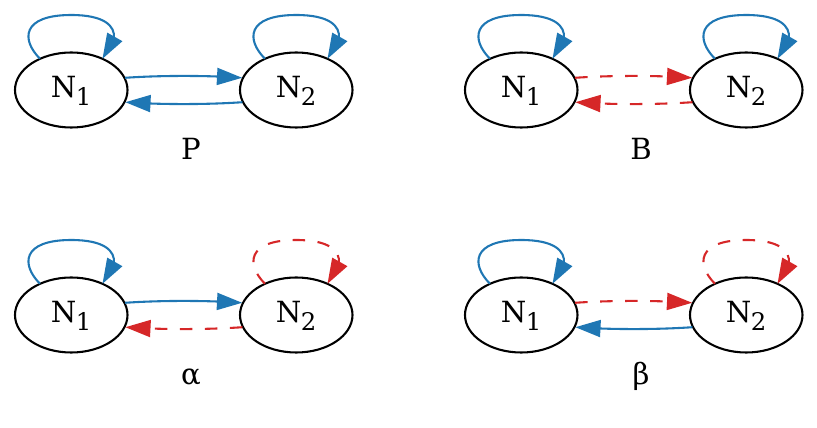}
    \caption{Four configurations corresponding to the fixed points with attitudes $x_{ij}=\pm 1$ for two groups with $N_1$ and $N_2$ individuals. The continuous blue arrows mean positive attitudes, and the red dashed arrows -- negative ones.}
    \label{fig:graphs}
\end{figure}

Each fixed point ($\dot{x}_{ij}=0$, $i,j=1,2$) is represented
by a quadruple ($x^*_{11},x^*_{22},x^*_{12},x^*_{21}$). 
In zero field the most frequent are four stable fixed points: the paradise state $(+1,+1,+1,+1)$,
the balanced state with enmity $(+1,+1,-1,-1)$, and two states where the directed intergroup relations are not reciprocated: $(+1,-1,+1,-1)$ and $(+1,-1,-1,+1)$. For brevity, these four states will be denoted as $P$, $B$, $\alpha$, and $\beta$ from now on. They are depicted in Fig.~\ref{fig:graphs}. All 16 fixed points considered are listed in Table~\ref{tab:stab_cond}, together with the stability conditions dependent on the field components. 
Since at the fixed points for which $x^*_{ij}=\pm 1$ the Jacobian is diagonal, the stability conditions (all eigenvalues negative) can be easily obtained from Eq.~\eqref{eq:x}. 

\begin{figure}
    \centering
    \includegraphics[width=0.99\linewidth]{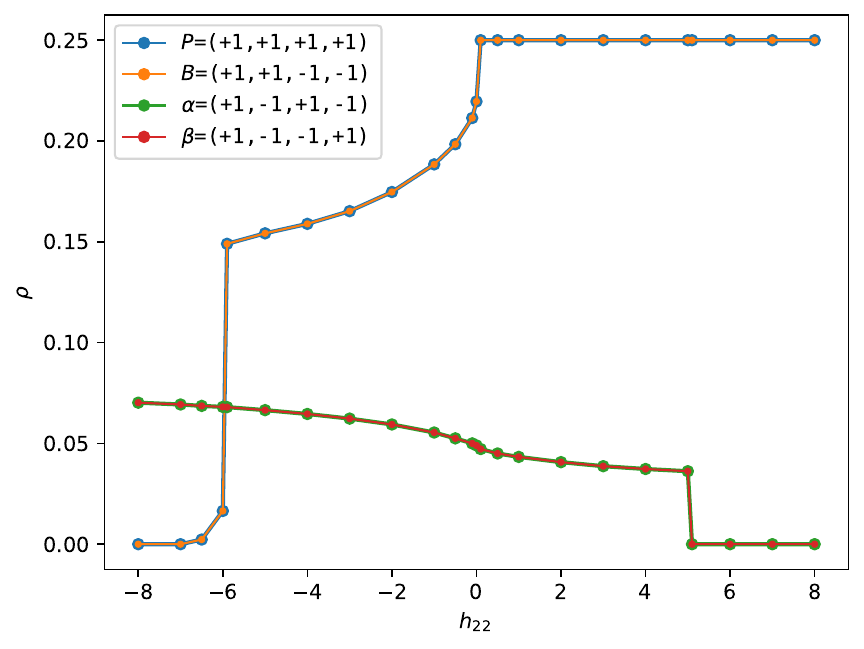}
    \caption{Frequency $\rho$ of the configurations $P=(+1,+1,+1,+1)$, $B=(+1,+1,-1,-1)$, $\alpha=(+1,-1,+1,-1)$ and $\beta=(+1,-1,-1,+1)$ as dependent on the field $h_{22}$ at $h_{11}=h_{12}=h_{21}=0$.
    }
    \label{fig:h22}
\end{figure}

\begin{figure}
    \centering
    \includegraphics[width=0.99\linewidth]{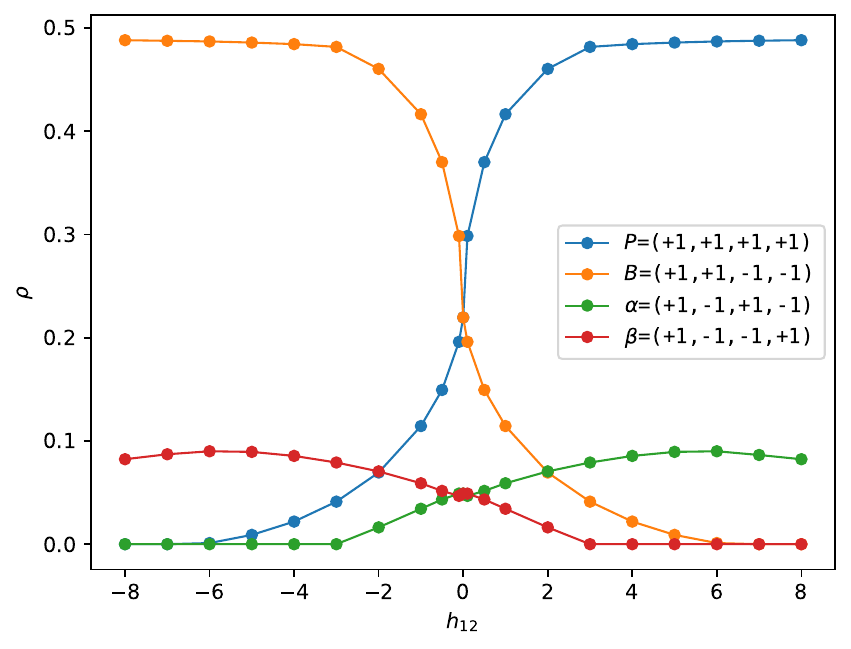}
    \caption{Frequency $\rho$ of the configurations $P=(+1,+1,+1,+1)$, $B=(+1,+1,-1,-1)$, $\alpha=(+1,-1,+1,-1)$ and $\beta=(+1,-1,-1,+1)$ as dependent on the field $h_{12}$ at $h_{11}=h_{22}=h_{21}=0$. 
    To obtain the dependence on $h_{21}$ at $h_{12}=0$, the curves for $\alpha$ and $\beta$ should be interchanged.}
    \label{fig:h12}
\end{figure}

Besides the paradise $P=(+1,+1,+1,+1)$, which is rare \cite{rare}, and the balanced phase $B=(+1,+1,-1,-1)$, which represents pure conflicts and therefore is undesirable, the phase $\beta=(+1,-1,-1,+1)$ seems to be realistic, as it represents one group dominant and the other, subordinated and internally conflicted. Finally, the phase $\alpha=(+1,-1,+1,-1)$ reminds a prison, where (ideal!) officers are necessary to prevent riots and conflicts between prisoners. As shown in Figs.~\ref{fig:h22} and \ref{fig:h12}, 
presenting frequencies $\rho$ of the considered final configurations relative to the total number of initial starting points,
the co-appearance of these asymmetric phases with $P$ or $B$ depends on the applied fields $h_{ij}$.

\begin{figure}
    \centering
    \includegraphics[width=0.99\linewidth]{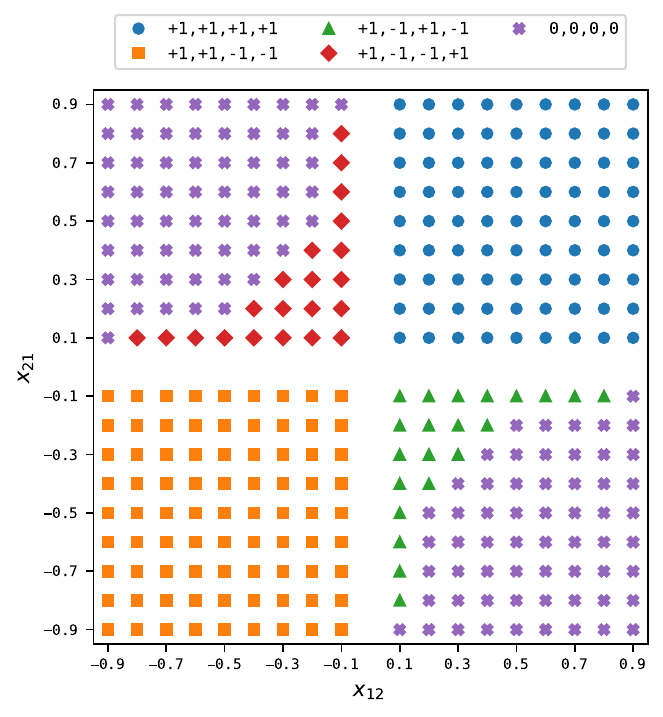}
    \caption{Final points of the evolution in a two-dimensional cross-section of the four-dimensional hypercube of initial states $x_{ij}$. Here $x_{11}=0.1$ and $x_{22}=-0.9$, and no external fields are applied. Spatial distribution of colors and symbols shows the state where the evolution ends: $P=(+1,+1,+1,+1)$, $B=(+1,+1,-1,-1)$, $\alpha=(+1,-1,+1,-1)$, $\beta=(+1,-1,-1,+1)$, and the one marginally stable (0,0,0,0).}
    \label{fig:theor}
\end{figure}

As a consequence of the symmetry encoded in Eq.~\eqref{eq:x}, the contribution of $h_{22}$ does not change the mutual ratio of the fractions $\rho$ of $\alpha$ and $\beta$. Hence, $\rho_\alpha(h_{22})=\rho_\beta(h_{22})$.
Also, since $h_{22}$ acts on the second coordinate $x_{22}^*$ of the fixed points $P=(+1,+1,+1,+1)$ and $B=(+1,+1,-1,-1)$, the related fractions are the same: $\rho_P(h_{22})=\rho_B(h_{22})$. 
Examples of both these rules are shown in Figs. \ref{fig:h22} and \ref{fig:h12} for $N_1=6$ and $N_2=3$. We note that once the fields $h$ are renormalized by the factor $1/N$, these pictures remain almost the same for $N_1=60$ and $N_2=30$. On the other hand, larger values of $N$ lead to more groups \cite{jm19}. This undermines our main assumption of two groups only, $i=1,2$.

The stability condition for the states $P$ and $B$ is $h_{22}>2-N_1-N_2$, and the one for the states $\alpha$ and $\beta$ is $h_{22}<N_1-N_2+2$. For the sake of completeness we note that out of this range, other fixed points become stable: two symmetric ones $(+1,-1,+1,+1)$, $(+1,-1,-1,-1)$ (stable for $h_{22}<2-N_1-N_2$), and two antisymmetric ones $(+1,+1,+1,-1)$, $(+1,+1,-1,+1)$ (stable for $h_{22}>N_1-N_2+2$).

The same symmetry arguments are helpful when evaluating differences between densities $\rho_\alpha$ and $\rho_\beta$. The field $h_{12}$ acts on the third coordinate $x_{12}^*$ of the fixed points, then its positive value enhances $\alpha=(+1,-1,+1,-1)$, but suppresses $\beta=(+1,-1,-1,+1)$. Further, $h_{21}$ acts on the fourth coordinate and works oppositely.
Consequently, $\rho_\alpha(h_{12})=\rho_\beta(h_{21})$, and $\rho_\beta(h_{12})=\rho_\alpha(h_{21})$. The related stability conditions are as follows. For states $P$ and $B$, $2-N_1-N_2<h_{12}<N_1+N_2-2$. For states $\alpha$ and $\beta$, $N_2-N_1<h_{12}<N_1-N_2$. The same ranges appear for $h_{21}$. 
In Table~\ref{tab:stab_cond}, 
all fixed points with $x^*_{ij}=\pm 1$ are listed
with the ranges of $h_{ij}$ where the given fixed point is stable.

The importance of a given fixed point can be measured by the size of its basin of attraction. 
This size is evaluated here as follows. 
We integrate Eq.~\eqref{eq:x} with initial conditions $x_{ij}(t=0)$, sampling the four-dimensional initial state space either systematically with a step size of 0.1 or randomly from a uniform distribution.
For a given fixed point, its size is just the fraction of trajectories that end up at this point, and it can be a measure of its ubiquity. 
To give an example, in Fig.~\ref{fig:theor} the cross-section 
is shown of the four-dimensional space of initial states, where symbols on the plane indicate the final points. There, the number of given symbols indicates the size of the attraction basin of a given fixed point. 
We are interested in this aspect of importance of the fixed points, as dependent on the field $h_{ij}$ applied to a given relation $x_{ij}$ according to Eq.~\eqref{eq:x}.

We note that while these stability conditions exclude marginal fixed points, such points can still be visible in computer simulations. We also note that Table~\ref{tab:stab_cond} and Figs.~\ref{fig:h22}--\ref{fig:h12} do not include marginally stable configurations. Among them, the fixed point $(0,0,0,0)$ is most prominent; for zero fields $h_{ij}$ it appears for almost half of all initial conditions. However, in this case, all four eigenvalues of the Jacobian are equal to zero.

\begin{figure*}
    \centering
     \includegraphics[width=\textwidth]{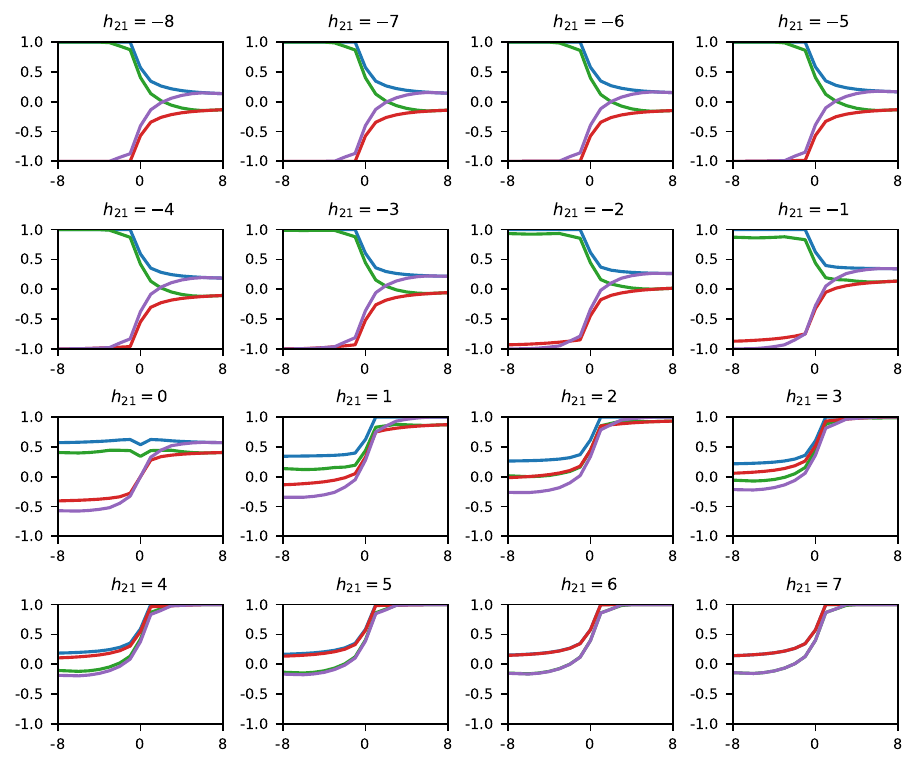}
    \caption{
    The mean values of attitudes
    $\bar x_{11}$ (blue), 
    $\bar x_{22}$ (green),
    $\bar x_{12}$ (purple), and
    $\bar x_{21}$ (red)
    versus $h_{12}$, 
    normalized to the number of simulations,
    for various fields $h_{21}=-8,..,7$ at $h_{11}=0$, $h_{22}=0$.
    }
    \label{fig:xijavg_norm_h12}
\end{figure*}

In Fig.~\ref{fig:xijavg_norm_h12}, a set of plots of $\bar{x}_{ij}$ is presented as dependent on the field $h_{12}$, for various values of $h_{21}$ : from $-8$ to $+7$.
For  $h_{21}<0$, these plots are qualitatively the same. Namely, for  $h_{12}$ below approximately $-2$, the phase $B$ appears: the diagonal elements $\bar{x}_{ii}=+1$, and the antidiagonal elements $\bar{x}_{12}$ and $\bar{x}_{21}$ are equal or close to $-1$. 
On the contrary, for $h_{12}$ larger than $+7$ we get $\bar{x}_{12}=\bar{x}_{11}$, both slightly positive, and $\bar{x}_{21}=\bar{x}_{22}$, both negative for $h_{21}<-2$. Leaving aside small absolute values of $\bar{x}_{ij}$ for $h_{12}$ larger than $+7$, the signs of these attitudes suggest an equivalence with the phase $\alpha$.
However, (still in the case $h_{21}<0$ and $h_{12}$ larger than $+7$) for $h_{21}>-2$ all attitudes $\bar{x}_{ij}$ become positive. Then, while the order of the variables indicates the phase $\alpha$, their signs in this range of fields suggest the phase $P$. Below we argue that the criterion of order is more appropriate.

For $h_{21}>0$ the behavior of $\bar{x}_{ij}$ is different. First, for $h_{12}$ larger than about $+3$, all matrix elements $\bar{x}_{ij}$ are close to $+1$; this marks the phase $P$ (paradise). For $h_{12}<0$, $\bar{x}_{ij}$ are of smaller values, positive or negative. For our purposes, their order matters: for $h_{21}=+1$, $\bar{x}_{12}<\bar{x}_{21}<\bar{x}_{22}<\bar{x}_{11}$, while for $h_{21}=+3$, $\bar{x}_{12}<\bar{x}_{22}<\bar{x}_{21}<\bar{x}_{11}$. These sequences suggest a transition from the balanced phase $B$ to the phase $\beta$, when $h_{21}$ increases. For even larger $h_{21}$, a degeneracy appears: $\bar{x}_{21}=\bar{x}_{11}>0$, and $\bar{x}_{12}=\bar{x}_{22}<0$.

The results shown in Fig. \ref{fig:xijavg_norm_h12} refer to the case where $h_{11}=h_{22}=0$, selected for presentation due to the related symmetries. In particular, the plots of the dependence $\bar{x}_{ij}$ on $h_{21}$ for selected $h_{12}$ (not shown here) can be obtained from those in Fig.~\ref{fig:xijavg_norm_h12} by exchange of $\bar{x}_{12}$ and $\bar{x}_{21}$. 
In the next section, we attempt to interpret some data from the literature in terms of field components.

\section{\label{sec:examples}Examples}

Our theoretical results on $\bar{x}_{ij}$ are normalized to the range $[-1;+1]$ by definition, while each real data set has its own scale. Therefore, they can only be compared qualitatively; the numbers should be taken as ordinal rather than cardinal. Consequently, the ordering (e.g., from largest to smallest) is our main tool. Also, when noise is taken apart, it makes sense to distinguish the increasing, constant, or decreasing character of the data.

The procedure is as follows. For each data set $z(ij)$, we find a set of calculated relations $x(ij)$ such that their order is the same as that of $z(ij)$.
The role of fitted parameters is played by the set of fields $h_{ij}$ . Having the data from the literature, we check their order (say, from small to large) and look for a reasonable set $h_{ij}$ such that this order is reproduced.
We note that within this procedure, a positive number taken from the data set that is clearly less than the values of other numbers from the same data set can be rightly interpreted as a negative relation. 
In other words, small departures from an otherwise homogeneous sample can be perceived as large. 
The effect is akin to the so called Charlie's Angels effect \cite{angels}. 

A subtle point is that the method is ambiguous. In particular, each configuration $z(ij)$ of the data could be mapped to the paradise phase by a linear transformation $x(ij)=az(ij)+b$, if $a$ is small and $b$ is close to +1. 
The solution to this ambiguity is to rely on a careful interpretation of the data.

\subsection{Republicans and Democrats}
\label{sec::repdem}
The first data source is the ANES (American National Election Studies)~\cite{mjk2}, which covers a wide range of data from which we select data on the attitudes of Democrats and Republicans toward each other. The appropriate column identified using the codebook was retrieved from the data set for the year in which the question of interest appeared in the survey.

The ANES data cover a 'feeling thermometer' for the Democratic and Republican parties~\cite{mjk2} over a long time, as this division is well-established in the United States. In our analysis, respondents are classified as "Democrats" or "Republicans" based on their self-assessment and general identification with a given party (statements such as "Generally speaking, do you usually think of yourself as a Democrat/a Republican"), and only explicit statements are considered. The party 'feeling thermometer' first appeared in 1978 and was repeated every two years until 2004 and then every four years thereafter. The respondents provide answers ranging from 0 to 100 (which correspond
to attitudes $x_{ij}$ between $-1$ and $+1$ in our model), and the values are considered only when the respondent expresses their identification with a given party and their attitude toward both parties. The number of respondents increased significantly in 2012, as more survey channels were used. An interesting observation, though irrelevant to our analysis, is that in all years, the number of people identifying as Democrats exceeded the number of Republicans.

\begin{figure}
    \centering
    \includegraphics[width=0.99\linewidth]{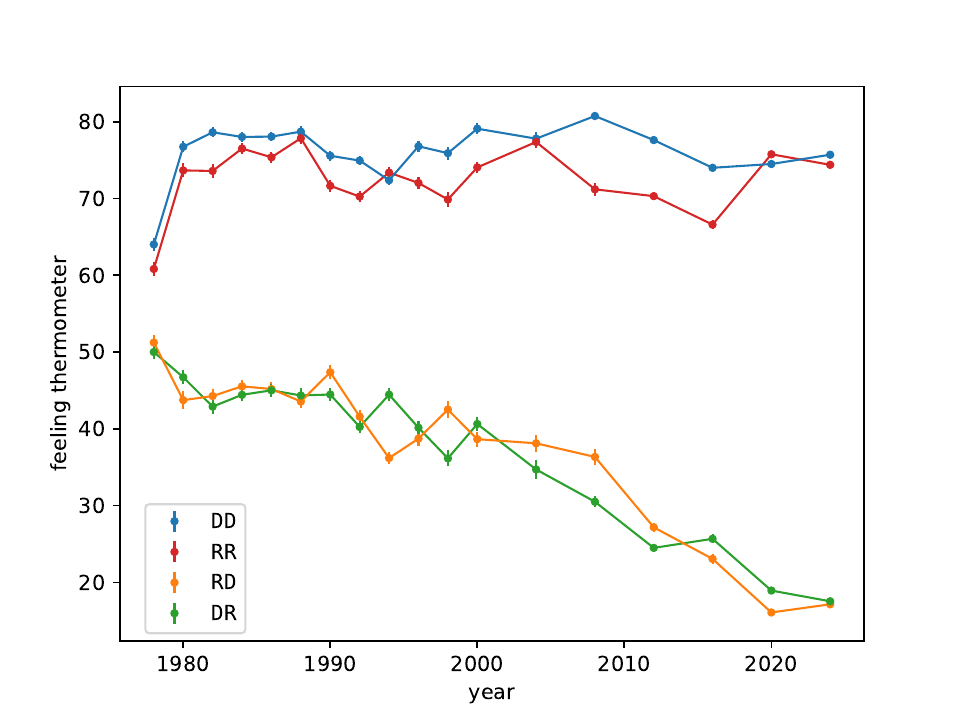}
    \caption{The attitudes of Republicans (R) and Democrats (D) in US in 1980--2024~\cite{mjk2}. XY is the attitude of X towards Y. This configuration is an example of symmetric fixed point $B$ (balanced): $(+1,+1,-1,-1)$. The increasing split can be interpreted as a simultaneous decrease of the fields $h_{12}$ and $h_{21}$.}
    \label{fig:us}
\end{figure}

An example of a symmetric configuration of attitudes is the split between Democrats and Republicans in the United States~\cite{splitus1,splitus2}. This behavior can be attributed to the case where $h_{12}$ and $h_{21}$ decrease from a small value. Such changes of the fields reflect the expectation that both the relation of Democrats to Republicans and the relation of Republicans to Democrats, once split, decrease in time even more~\cite{splitus1,splitus2}.

Suppose that according to Fig.~\ref{fig:h12}, the variations of the densities of particular fixed points can be written as  $\rho_P=0.25+C\varepsilon$, $\rho_B=0.25-C\varepsilon$, $\rho_\alpha=0.05-C'\varepsilon$, and $\rho_\beta=0.05+C'\varepsilon$, where $C>0,C'>0$ are linearization coefficients and $\varepsilon$ is the variation of $h_{12}$. Similarly, we can write $\rho_P=0.25+C\varepsilon$, $\rho_B=0.25-C\varepsilon$, $\rho_\alpha=0.05+C'\varepsilon$, and $\rho_\beta=0.05-C'\varepsilon$, where  the same $\varepsilon$ is the variation of $h_{21}$. 
The sum of the changes in the densities with $\varepsilon<0$ is negative for $\rho_P$, positive for $\rho_B$, and zero for both $\rho_\alpha$ and $\rho_\beta$. Then the consequence of negative $\varepsilon$ is that $\rho_P$ is replaced by $\rho_B$. In effect, both $x_{11}^*$ and $x_{22}^*$ remain unchanged, and both $x_{12}^*$ and $x_{21}^*$ decrease with $\varepsilon$, in accordance with the data shown in Fig.~\ref{fig:us}.

\subsection{Immigrants vs Locals}
\label{sec::imloc}
\begin{figure*}
    \centering
    \includegraphics[width=0.99\linewidth]{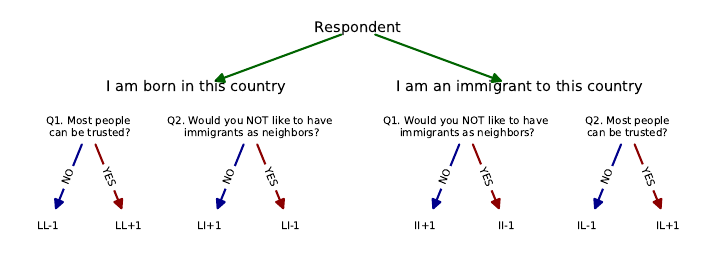}
    \caption{Respondents are divided into two groups: locals and immigrants. Regardless of this division, each respondent receives two questions: "\textit{Most people can be trusted}" and "\textit{Could you please mention any that you would not like to have as neighbors? – Immigrants/foreign workers}". The answer allows for determining the values of LL and IL, and IL and II for the first and second questions, respectively.
    }
    \label{fig:nlsche}
\end{figure*}

The next data source is the World Values Survey Association (WVSA)~\cite{mjk3}, which, among other things, provides information on being a native-born citizen (born in a given country) or an immigrant. However, there are no questions directly addressing, for example, the thermometer of feelings toward people of other races or nationalities, but there are questions like "\textit{Could you please mention any that you would not like to have as neighbors? – Immigrants/foreign workers}" and "\textit{Most people can be trusted}" which can be used to assess these feelings~\cite{mjk4,mjk5}.
Suppose that we have a variable $R$ with two possible values: 1 -- I am born in this country, and 2 -- I am an immigrant to this country. 
Then, the response to the statement "\textit{Most people can be trusted}" can be interpreted as a general feeling towards other people, and in our model, it is set as a value in the relationship between LL (local-local) and IL (immigrant-local). In this case, two answers are possible: 1 -- Most people can be trusted and 2 -- Need to be very careful. The question "\textit{Could you please mention any that you would not like to have as neighbors? – Immigrants/foreign workers}" was used as a feeling thermometer for the LI (local-immigrant) and II (immigrant-immigrant) relationships (possible answers: 1 -- Mentioned and 2 -- Not Mentioned). 
In this way, the separated information on the relation with neighbors makes the general issue on "most people" limited to local people.
Taking these assumptions into account, four values were obtained for each respondent according to the scheme presented in Fig.~\ref{fig:nlsche}.

\begin{figure}
    \centering
    \includegraphics[width=0.99\linewidth]{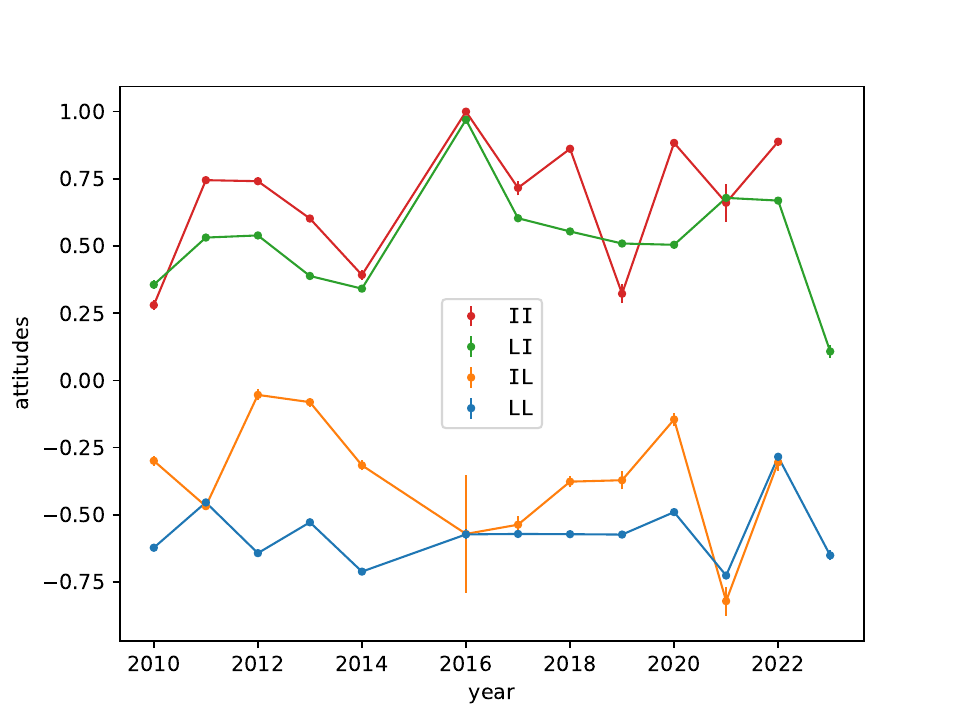}
    \caption{The structure of the graph of attitudes:
    Imigrants vs Imigrants (II),  Locals (non-immigrants) vs Immigrants (LI) etc.~\cite{mjk4,mjk5}
    The structure is equivalent to the fixed point $\beta$.
    }
    \label{fig:nl}
\end{figure}

As shown in Fig.~\ref{fig:nl}, the structure of attitudes is equivalent to the phase $\beta$. The question arises as to what configuration of applied fields can reproduce this phase. The solution can be found in Fig.~\ref{fig:xijavg_norm_h12}, for $h_{12}<-2$ and $h_{21}>2$, with the diagonal field components $h_{ii}$ equal to zero.

A comment should be added on the choice of indices. If I=1 and L=2, then $N_1=N_I$, $N_2=N_L$, and $\Delta N=N_I-N_L$. 
As shown in Fig.~\ref{fig:nl}, both relations toward immigrants are positive; this is the phase $\beta =(+1,-1,-1,+1)$. 
The stability conditions for this phase, given in the 8-th line of Table~\ref{tab:stab_cond}, depend on $\Delta N=N_I-N_L$. 
If we set I=2 and L=1, both relations toward immigrants remain positive. 
This fact is reproduced for the phase, say, $\beta' =(-1,+1,+1,-1)$. 
Its stability conditions, given in the 13-th line of Table~\ref{tab:stab_cond}, depend on $\Delta N =N_L-N_I$.

\subsection{Marriages}
\label{sec::mar}
The data analyzed are related to the respondents' preferences for their close relatives to marry people of the same or different race~\cite{gcc}. The results presented are for respondents who identify as White or Black. Data on this topic are available every two years from 2000 to 2018, and then in 2021, 2022, and 2024. The possible answers are: 'strongly favor', 'favor', 'neither favor nor oppose', 'oppose', and 'strongly oppose' which in our calculations were mapped as $(1.0, 0.5, 0, -0.5, -1.0)$ respectively.

\begin{figure}
    \centering
    \includegraphics[width=0.99\linewidth]{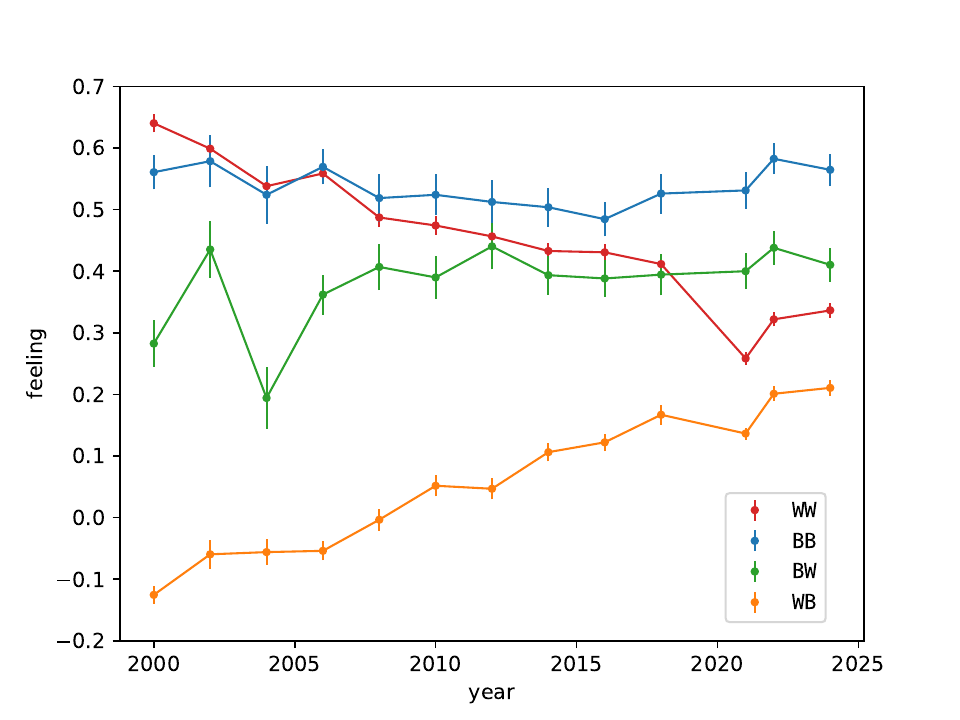}
    \caption{Willingness to marry: Whites with Blacks (WB), Blacks with Whites (BW) etc. \cite{gcc}}
    \label{fig:marriage}
\end{figure}

In Fig.~\ref{fig:marriage}, the time dependence is shown of the relations between Afro-Americans (termed 'Blacks' for brevity) and Whites, both in the US~\cite{gcc}. The lowest curve (WB) is related to the feeling of Whites when somebody in the family marries a Black. Here we are seeing growing acceptance of interracial marriage. This is a consequence of a shift in the social landscape, driven by several factors, including a growing cultural acceptance of diversity in general and growing ethnic diversity in the United States, where African Americans no longer constitute the largest racial minority.

 Taking into account only the order of the data, we assign the variables from top to bottom as $+1$, $+1$, $-1$, $-1$. Before about 2017 where the curves cross, this procedure gives BB, WW, BW and WB, as in the balanced phase $B$. After 2017, we get the order BB, BW, WW and WB, i.e. $x_{11}>x_{12}>x_{22}>x_{21}$. With the order accepted above ($x_{11},x_{22},x_{12},x_{21}$) we get the order $(+1,-1,+1,-1)$ -- the phase $\alpha$. We note that the reduction of the state to the ordering of the variables is akin to the methods of symbolic dynamics \cite{hbl}.

In our numerical results, the transition $B \to \alpha$ is visible, for example, for the field configurations $h_{11}=h_{22}=0$, $h_{12}$ positive and $h_{21}$ negative. Taking into account the symmetry when swapping indices 1 and 2, we also expect the transition from the balanced phase $B$ to the phase $\beta$, and we see it indeed in the numerical results. In both cases, the transition is triggered by an increase in an antidiagonal field component $h_{12}$ or $h_{21}$. In both cases, $\bar{x}_{ii}$ decreases for some $i$, and this process undermines the balanced equilibrium.

\subsection{Sympathies and religion} 
\label{sec::rel}
Data provided by ANES (American National Election Studies)~\cite{mjk2} also include information on opinions about individuals who declare a specific religion. The analysis included three denominations—Roman Catholic (C), Protestant (P), and Jewish (J)—because they are separated in the question about the respondent's religion (the remaining religions are treated as a single category). Opinions are expressed in the questions "Jews/Christians/Protestants - feeling thermometer", with rates in the range 0--100, corresponding to the model attitudes between $-1$ and $+1$.
For Jews and Protestants, this question has been present in surveys since 1968, while for Christians, it has only been included since 2008.

\begin{figure}
    \centering
    \includegraphics[width=0.99\linewidth]{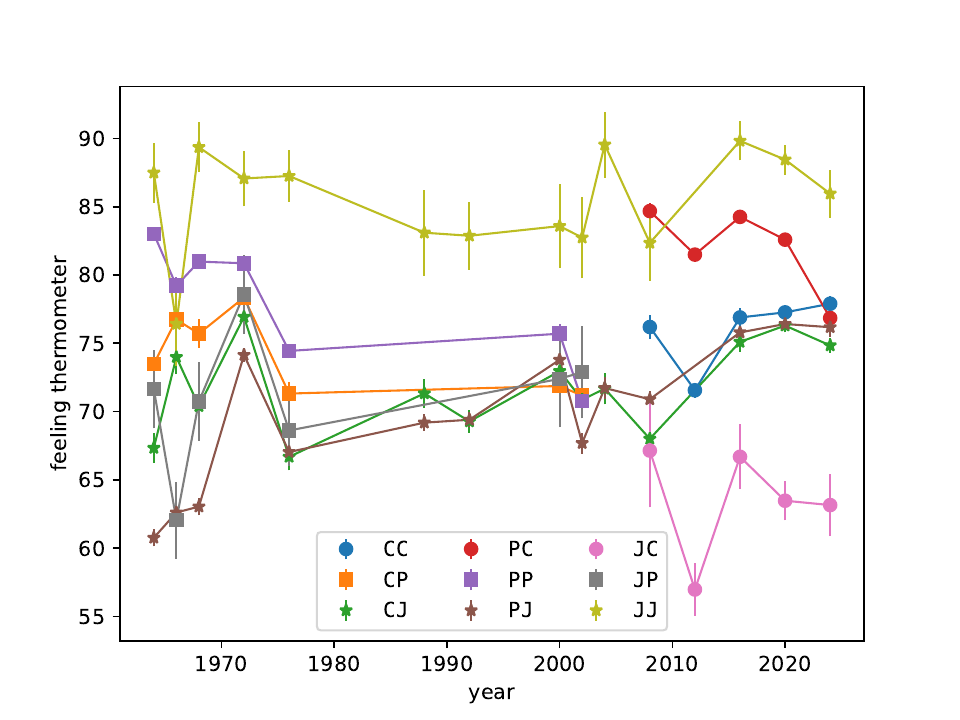}
    \caption{Sympathies towards the same/different confession members:
    Roman Catholic (C), Protestant (P), and Jewish (J).
    }
    \label{fig:rel}
\end{figure}

In Fig.~\ref{fig:rel} we see the attitudes towards a believer of the same or the other religion. Clearly, the highest values are assigned to the relation of Jewish to Jewish followers (JJ), when compared to the attitudes of Jews to Protestants (JP) and Catholics (JC), of Protestants and Catholics to Jews (PJ and CJ), and to the directed relations between Protestants and Catholics. 
Briefly, when asked if their sympathies depend on religion, people say: No.
According to our interpretation, when translated to a number, a natural representation of this indifference is zero. The only exception is that for adherents of Judaism, their coreligionists are more sympathique; hence the latter relation is positive. Also, the data allow us to treat Protestants and Catholics as one group. 

This configuration of attitudes is reproduced 
with the numerical results for the field parameters $h_{12}=h_{21}=h_{22}=0$ and $h_{11}\ge 1$ . There, $\bar{x}_{11}=1$, while all remaining ones $\bar{x}_{ij}=0$. It appears that in an otherwise indifferent society people of one religion -- in our case the Judaic one -- get a relatively strong support from their coreligionists. We should add that the indifference,  visible in the calculations as $\bar{x}_{ij}=0$ except $i=j=1$, manifests in the data shown in Fig.~\ref{fig:rel} as a band of attitudes close to the value 70, while we could expect 50 as the mean value of two extremes. Here again we recall the ordinal character of the calculated numbers. It should also be noted that while $\bar{x}_{12}$ is sensitive to a variation of $h_{12}$, the remaining relations $\bar{x}_{21}$ and $\bar{x}_{22}$ are not.

\section{Discussion}

Our approach consists of two elements. The first is the dynamics of intra-group and inter-group attitudes $x_{ij}$, which reflects the tendency of the system to reach a structurally balanced state. This dynamics is given in Eq.~\eqref{eq:x}. Particular attention is paid to jammed states (stationary and imbalanced), where the symmetry of mutual attitudes is broken: $x_{12}\ne x_{21}$. The second element is the inclusion of the social environment, encoded here in the form of field components $h_{ij}$. The ranges of $h_{ij}$ are determined where particular fixed points of Eq.~\eqref{eq:x} are stable. The main result of this part of the work is the classification of attitudes in systems of two groups, together with their conditions of stability, co-occurrence, and frequencies.

In Section \ref{sec:examples}, we apply this mathematical approach to interpret the datasets on the following issues: the growing split of American society into Republicans and Democrats, the attitudes towards marriages between members of different groups, the relations between people of different religions, and the relations of groups of immigrants with the host societies. The latter have been collected by the World Values Survey. To match the data with the model, they have to be adjusted to the ranges $x_{ij} \in [-1;1]$. As a result, two non-zero field components out of four appear to be enough to interpret the data.

To summarize the text, longitudinal data on attitudes represented by the matrices $x_{ij}$ are used to decipher social fields that allow reproducing the observed data. 
Basically, the fields serve here as independent variables; they represent the state of a social environment~\cite{KL}, and this state is expected to form inter-group and intra-group attitudes. 
The information encoded in the fields $h_{ij}$ is extracted from the comparison of the results of the calculations with the data. The advantage is that the fields can be interpreted in sociological terms more easily than fixed points. In the case discussed in Section \ref{sec::repdem} we see an increasing hostility between Republicans and Democrats in the US. Section \ref{sec::imloc} refers to some kind of solidarity of immigrants in different countries. Section \ref{sec::mar} shows an increasing tolerance for interracial marriages, again in the US. Section \ref{sec::rel} demonstrates a clear preference for Jews when a Jewish person is going to sympathize with a follower of this or that religion. 
Our results indicate that a tendency to structural balance, encoded in Eq.~\eqref{eq:x}, is a common thread of all cases considered above. This text can be seen as a step towards a classification of conflicts in terms of the attitudes of competing groups. Here, the modeling is limited to the case of two groups. More configurations for larger systems have been advertised in~\cite{jm19}. It seems that our method -- averaging over fixed points -- can be applied in those cases as well.

\begin{acknowledgments}
This research was supported by a subsidy from the Polish Ministry of Science and Higher Education. 
We are grateful to our Reviewers for their insightful comments.
\end{acknowledgments}

\section*{Data Availability}
The data that support the findings of this article are publicly 
available~\cite{mjk2,splitus1,splitus2,mjk3,mjk4,mjk5,gcc}. 


\begin{thebibliography}{35}
\bibitem [{def()}]{def}%
  \BibitemOpen
  \href@noop {} {}\bibinfo {note} {Instead of 'field', we could use 'pressure',
  which is easily read as 'social influence'. We remain with 'field' to
  recognize the contribution of Kurt Lewin. Also, pressure is a scalar
  quantity; in our case we have four components $h_{ij}$,
  $i,j=1,2$.}\BibitemShut {Stop}%
\end{thebibliography}

%


\end{document}